%% file: main.tex
\documentclass[10pt,conference]{IEEEtran}
\usepackage[T1]{fontenc}
\IEEEoverridecommandlockouts

\usepackage{pifont}

\usepackage{cite}
\usepackage{amsmath,amssymb,amsfonts}
\usepackage{algorithm}
\usepackage{algpseudocode}
\usepackage{graphicx}
\usepackage{textcomp}
\usepackage{xcolor}
\usepackage{booktabs}
\usepackage{array}
\usepackage{arydshln}
\usepackage{tikz}
\usetikzlibrary{automata,arrows.meta,positioning}
\usepackage{listings}
\usepackage{xurl}
\definecolor{snippetline}{RGB}{120,120,120}
\definecolor{snippetcomment}{RGB}{125,35,55}
\definecolor{snippetkeyword}{RGB}{0,90,180}
\definecolor{snippetstring}{RGB}{35,120,55}
\definecolor{snippetbg}{RGB}{250,250,248}
\definecolor{snippetrule}{RGB}{185,185,185}
\definecolor{defecttagbg}{RGB}{252,232,232}
\definecolor{defecttagfg}{RGB}{130,35,40}
\definecolor{rqanswerbg}{RGB}{255,250,232}
\colorlet{snippetnumber}{black}
\colorlet{snippetcomment}{black}
\colorlet{snippetkeyword}{black}
\colorlet{snippetstring}{black}
\colorlet{defecttagfg}{black}
\lstdefinestyle{paylens}{
  basicstyle=\ttfamily\scriptsize,
  numbers=left,
  numberstyle=\tiny\color{snippetnumber},
  stepnumber=1,
  numbersep=4pt,
  frame=tb,
  framerule=0.4pt,
  rulecolor=\color{snippetline},
  breaklines=true,
  columns=fullflexible,
  keepspaces=true,
  showstringspaces=false,
  xleftmargin=1.0em,
  framexleftmargin=0.2em,
  framesep=2pt,
  aboveskip=0.45em,
  belowskip=0.25em,
  captionpos=b
}
\lstdefinestyle{paysem}{
  language=Python,
  basicstyle=\ttfamily\scriptsize,
  numbers=none,
  backgroundcolor=\color{snippetbg},
  frame=tb,
  framerule=0.3pt,
  rulecolor=\color{snippetrule},
  breaklines=true,
  columns=fullflexible,
  keepspaces=true,
  showstringspaces=false,
  xleftmargin=0.35em,
  xrightmargin=0.35em,
  framexleftmargin=0.45em,
  framexrightmargin=0.45em,
  framesep=3pt,
  aboveskip=0.45em,
  belowskip=0.25em,
  captionpos=b,
  abovecaptionskip=0.15em,
  belowcaptionskip=0.2em,
  commentstyle=\color{snippetcomment},
  keywordstyle=\color{snippetkeyword},
  stringstyle=\color{snippetstring},
  morekeywords={if,return,try,except,for,while,True,False,None}
}

\newcounter{defectfamily}
\newcommand{\defecttag}[1]{\par\vspace{0.35em}\noindent
  \refstepcounter{defectfamily}{\setlength{\fboxsep}{1.6pt}\colorbox{defecttagbg}{\strut\textbf{D\arabic{defectfamily}}}\hspace{0.15em}\colorbox{defecttagbg}{\strut\textbf{\textcolor{defecttagfg}{#1}}}}\hspace{0.35em}\ignorespaces
}

\newcommand{\agenttag}[1]{Agent~\ensuremath{\mathcal{#1}}}

\newcommand{\agentheading}[2]{\par\smallskip\noindent\textbf{\agenttag{#1}: #2.}\hspace{0.25em}\ignorespaces
}

\newcommand{\flowstep}[1]{\tikz[baseline=(s.base)]{\node[draw=black!65,text=black,circle,inner sep=0.15pt,minimum size=1.05em,line width=0.25pt,font=\scriptsize\bfseries] (s) {#1};}}

\newcommand{\rqanswer}[2]{\par\smallskip\noindent
  {\setlength{\fboxsep}{4pt}\colorbox{rqanswerbg}{\parbox{\dimexpr\columnwidth-2\fboxsep\relax}{\textbf{Answer to #1.} #2}}}\par\smallskip
}

\DeclareRobustCommand{\paysem}{\textsc{PaySem}}

\def\BibTeX{{\rm B\kern-.05em{\sc i\kern-.025em b}\kern-.08em
    T\kern-.1667em\lower.7ex\hbox{E}\kern-.125emX}}
\makeatletter
\def\ps@paysemfirstpage{\def\@oddhead{\normalfont\footnotesize\hfil
    2027 IEEE/ACM 49th International Conference on Software Engineering (ICSE)\hfil}\let\@evenhead\@oddhead
  \def\@oddfoot{\normalfont\footnotesize
    \rlap{\begin{tabular}[t]{@{}l@{}}XXXX-XXXX/XX/\$XX.00 \copyright~20XX XXX\\
      DOI 10.1109/XXXXX.XXXX.XXXXX
    \end{tabular}}\hfil XXX\hfil}\let\@evenfoot\@oddfoot
}
\makeatother
\begin{document}
\bstctlcite{BSTcontrol}

\title{The Price of Autonomy: Defining and Detecting Defects in the x402 Agent Payment Ecosystem}

\makeatletter
\newcommand{\linebreakand}{\end{@IEEEauthorhalign}\hfill\mbox{}\par
  \mbox{}\hfill\begin{@IEEEauthorhalign}
}
\makeatother

\author{
\IEEEauthorblockN{Shijian Chen}
\IEEEauthorblockA{
The Hong Kong Polytechnic\\
University\\
24056659r@connect.polyu.hk}
\and
\IEEEauthorblockN{Zexu Wang}
\IEEEauthorblockA{
School of Cyberspace Security\\
Hainan University\\
w1060828499@gmail.com}
\and
\IEEEauthorblockN{Shuohan Wu}
\IEEEauthorblockA{
Zhejiang University\\
tommmwu@zju.edu.cn}
\linebreakand
\IEEEauthorblockN{Catherine C. Liu}
\IEEEauthorblockA{
The Hong Kong Polytechnic\\
University\\
macliu@polyu.edu.hk}
\and
\IEEEauthorblockN{Jing Cai}
\IEEEauthorblockA{
The Hong Kong Polytechnic\\
University\\
jing.cai@polyu.edu.hk}
\and
\IEEEauthorblockN{Ting Chen}
\IEEEauthorblockA{
University of Electronic\\
Science and Technology of China\\
brokendragon@uestc.edu.cn}
\linebreakand
\IEEEauthorblockN{Xiaohu Yang}
\IEEEauthorblockA{
College of Computer Science\\
and Technology\\
Zhejiang University\\
yangxh@zju.edu.cn}
\and
\IEEEauthorblockN{Jiachi Chen\textsuperscript{*}}
\IEEEauthorblockA{
The State Key Laboratory of\\
Blockchain and Data Security\\
Zhejiang University\\
Hangzhou High-Tech Zone (Binjiang)\\
Institute of Blockchain\\
and Data Security\\
chenjiachi@zju.edu.cn}
\thanks{* Corresponding author.}
}

\maketitle
\thispagestyle{paysemfirstpage}

\begin{abstract}
x402 is an emerging payment protocol designed for large language model (LLM)-powered agents. It integrates payments into standard HTTP interactions: an HTTP 402 response asks the agent to pay, and the agent retries the request after completing the payment. Since its launch in 2025, x402 has rapidly developed into an active agent-payment ecosystem, processing over 100 million payments. As x402 is increasingly adopted in paid agent workflows, implementation defects in this payment may directly lead to financial loss. However, the code-level risks associated with x402 remain poorly understood.

To address this gap, we conduct the first empirical study of x402 agent-payment defects. Starting from 545 x402-related GitHub repositories and 178,961 development artifacts, we identify 90 unique defect-evidence artifacts from 37 repositories. We then apply open card sorting to classify these artifacts into nine defect categories, revealing recurring problems such as \textit{missing payment bindings} and \textit{settlement inconsistencies}. Building on these defect categories, we design \paysem{}, a detector that combines static program analysis with LLM-assisted semantic review. \paysem{} extracts code-level facts from x402 implementations, connects them in a payment-flow graph, and slices the graph to expose candidate instances of the nine defects. LLM agents then review each slice for payment-path coherence and category fit, while deterministic checks confirm reportable findings. On the curated dataset, \paysem{} confirms 82 true positives among 90 known defects, achieving 96.5\% precision, 91.1\% recall, and a 93.7\% F1 score. In a large-scale run over an expanded top-300 repository set, \paysem{} reports 85 new issues, \textcolor{black}{77 of which are manually validated by the authors}. By the submission date, developers had acknowledged 16 reports and fixed the corresponding code in 11 projects.

\end{abstract}

\input{tex/all}

\clearpage

\bibliographystyle{IEEEtran}
\AddToHook{cmd/thebibliography/after}{\let\originalbibitem\bibitem
  \RenewDocumentCommand{\bibitem}{o m}{\color{black}\IfNoValueTF{#1}{\originalbibitem{#2}}{\originalbibitem[#1]{#2}}\ignorespaces
  }}
\bibliography{references}

\end{document}

%% file: tex/all.tex
\input{tex/s1_introduction}
\input{tex/s2_bg}

\input{tex/s3_empirical_study}
\input{tex/s4_method}

\input{tex/s5_eval}
\input{tex/s6_discussion}
\input{tex/s7_relatedwork}

\input{tex/s8_conclusion}

%% file: tex/s1_introduction.tex
\section{Introduction}

LLM-based agents are increasingly integrated into software workflows that invoke external tools, APIs, data sources, and multi-step services~\cite{huang2024understanding,hou2025model,wang2024survey}. As these workflows begin to access paid resources, payment is shifting from traditional human-mediated processes, such as manual billing, subscriptions, and checkout pages, toward machine-executable protocol logic embedded directly within software workflows~\cite{amariles2026ai,zhang2026sok,ap2,acp,x402launch,mpp,huang2026capability}. x402 has emerged as a prominent infrastructure for this setting by assigning HTTP 402 a concrete role in machine-readable payment negotiation. In a typical x402 workflow~\cite{x402whitepaper}, an agent first requests a protected resource, while the resource server responds with an HTTP 402 status code and a set of payment requirements. The client agent then retries with a payment proof, and the resource is released only after the payment is verified and settled. 

Since its launch in 2025, x402 has seen rapid adoption across APIs, applications, and AI agents, reportedly processing over 100 million payments within months~\cite{x402v2}. This adoption turns x402 from a protocol-design issue into a software engineering concern: payment logic is now implemented, modified, and deployed by ordinary application developers. Mistakes in this code can release paid resources before settlement succeeds, accept payment proofs that are not bound to the server-declared amount or recipient, or otherwise disrupt payment-controlled service access.
Recent work has examined x402 and agent payment from security perspectives, including attacks on x402 flows~\cite{li2026five}, free-riding risks~\cite{ling2026free}, middleware hardening~\cite{stantchev2026hardening}, and broader agent-payment security challenges~\cite{zhang2026sok,vaziry2025towards}. However, these studies do not provide a systematic empirical account of code-level defects in the x402 payment ecosystem. Developers and researchers still lack an understanding of defects occurred in real repositories, and how they can be detected.

To address this gap, we conduct the first empirical study of code-level x402 agent payment defects. We build a large artifact corpus from 545 x402-related GitHub repositories, including 9,814 issues, 31,422 pull requests, and 137,725 commits. Since most development artifacts are unrelated to payment defects, we first apply a high-recall retrieval strategy based on common defect terms and x402/payment unique terms. We then use LLM-assisted scoping to identify artifacts that discuss code-level payment behavior. After manual validation, the final taxonomy dataset contains 90 unique defect-evidence artifacts from 37 repositories, including 43 commits, 38 pull requests, and 9 issues. We further use open card sorting~\cite{spencer2009card} to classify these defects. A three-author review team with backgrounds in software engineering and blockchain/payment systems inspects the retained artifacts, extracts structured evidence about the affected payment-flow stages and failure conditions, iteratively groups cases by shared failure modes, and discusses disagreements until reaching consensus. This process yields nine defect categories, including \textit{recipient binding omissions, settlement inconsistency, payment-header mismatches,} and \textit{client retry-state failures}. These categories show that x402 defects are recurring payment-flow problems in real implementations rather than isolated mistakes.

Based on these defect categories, we design \paysem{}, a detector for x402 payment defects that combines static program analysis with LLM-assisted semantic review. The key idea is to reason about x402 implementations through payment-flow slices rather than isolated API calls. \paysem{} first locates x402-related code surfaces and extracts source-level facts about payment requirements, payment proofs, verification calls, settlement results, and resource-release points. It then organizes these facts into a payment-flow representation and constructs slices that connect the relevant stages of an x402 payment path. Guided by the nine defect categories, \paysem{} generates defect candidates from these slices. LLM-assisted review is used to assess whether the extracted slice represents a coherent payment flow and whether the candidate matches the intended defect boundary. Each reported finding is finally confirmed by deterministic checks that require concrete source locations and a consistent payment-flow slice.

We evaluate \paysem{} on both the curated dataset from our empirical study and a large-scale repository set. On the curated dataset, \paysem{} confirms 82 true positives among 90 known defects, achieving 96.5\% precision, 91.1\% recall, and a 93.7\% F1 score. We then run \paysem{} on an extended set of 300 repositories to collect new issues finding. \paysem{} reports 85 new issues, of which \textcolor{black}{the authors confirm 77 as x402 defects through manual review}. To obtain external validation, we report selected findings to developers. By the submission date, we had received 17 \textcolor{black}{substantive public responses}, while 16 acknowledged the reported defect mechanisms, and 11 projects had already fixed the corresponding code. These results show that x402 agent payment defects already occur in real repositories and that \paysem{} can support developers in auditing deployed x402 agent payment code. Therefore, this paper makes the following contributions:

\begin{itemize}
    \item 
    We conduct the first empirical study of code-level x402 agent payment defects, producing a nine-category taxonomy and releasing the first publicly available dataset of x402 code defects.
    \item 
    We design \paysem{}, a detector that combines static program analysis with LLM-assisted semantic review, and demonstrate its effectiveness with 96.5\% precision, 91.1\% recall, and a 93.7\% F1 score on known defects.
    \item 
    We deploy \paysem{} in the wild, uncovering 85 new issues. \textcolor{black}{The authors verify 77 of these findings by manually inspecting the code}. Our reports to developers have led to 16 acknowledgments and 11 code fixes.
\end{itemize}

%% file: tex/s2_bg.tex
\section{Background}

\subsection{Agent Payment}

Agent payment~\cite{acp,ap2,x402launch,mpp,acharya2025secure,uddin2026apex,huang2026capability} refers to payment mechanisms that allow LLM agents to pay for digital resources during task execution, rather than relying on a separate human checkout step or manually provisioned credentials. 
Its emergence is closely tied to the shift from conversational agents to action-taking agents. As agents begin to call APIs, access hosted tools, retrieve paid data, use model services, and interact with other software systems on behalf of users, payment becomes part of the execution path rather than a separate business process~\cite{amariles2026ai,ehtesham2025survey}. 
This shift exposes a mismatch between agent workloads and traditional payment mechanisms. 
Existing online payments~\cite{solat2017security,jain2021overview,lowry2006online,lindstrom2024subscription,verma2025subscription} typically assume a human-facing checkout page, an account-level subscription, a pre-provisioned API key, or a billing relationship established before execution. However, these mechanisms are less suitable for short-lived, programmatic, and dynamically discovered requests since an agent may need to decide which service to call, learn the price of that service, and continue the task without interrupting the workflow for manual checkout.

Recent industry discussions frame agent payment as an infrastructure layer for the emerging agent economy. 
Commonly discussed scenarios include per-request API monetization, usage-based AI billing, pay-per-use data access, paid web content, and autonomous agents purchasing compute or services during a larger task. In these scenarios, agents are treated not only as software clients, but also as potential paying customers of APIs, websites, and digital services. This has led to a growing set of agent-payment protocols and platform integrations, including x402~\cite{x402launch,x402v2,x402whitepaper}, MPP~\cite{mpp}, AP2~\cite{ap2}, ACP~\cite{acp}, and Amazon Bedrock AgentCore Payments~\cite{awsAgentCorePayments}.

\subsection{x402}

\begin{figure}[t]
\centering
\includegraphics[width=0.9\columnwidth]{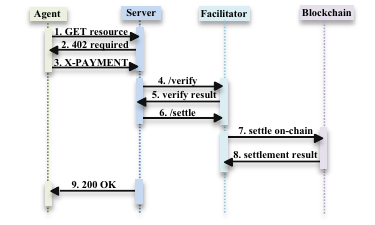}
\caption{Typical x402 payment flow.}
\label{fig:x402-lifecycle}
\end{figure}

x402 is an HTTP-native protocol for paid API and agent interactions. It gives the HTTP 402 Payment Required status code~\cite{gourley2002http} a concrete role in software execution: a service can reject an unpaid request with machine-readable payment requirements, and a client can retry the same request with a payment payload~\cite{x402how}. 
Figure~\ref{fig:x402-lifecycle} shows a simplified successful x402 workflow~\cite{x402whitepaper}. \flowstep{1} The agent sends a normal request for a protected resource. \flowstep{2} The server returns HTTP \texttt{402} with a payment requirement since the request is unpaid. \textcolor{black}{In a payment requirement, the \texttt{asset} field identifies the token accepted by the server, typically by its token address, while the amount unit refers to the token's smallest denomination~\cite{x402whitepaper}. For example, USDC uses six decimals, so \(10^6\) atomic units represent one USDC~\cite{circleUSDCDecimals}.} \flowstep{3} The agent constructs the payment payload and retries the request with \texttt{X-PAYMENT}. \flowstep{4}--\flowstep{5} The server verifies the submitted payload, commonly by calling a facilitator and receiving a verification result. \textcolor{black}{For example, this payload contains a signed authorization with \texttt{validAfter} and \texttt{validBefore} timestamps and a unique \texttt{nonce}. The timestamps define the authorization's validity window, whose length is not fixed by x402, while the nonce is checked for prior use and consumed upon execution to prevent replay.} \flowstep{6}--\flowstep{8} If verification succeeds, the server asks the facilitator to settle the payment. The facilitator submits or confirms the payment on the blockchain and returns the settlement result. \flowstep{9} Finally, after the payment flow succeeds, the server returns \texttt{200 OK} with the protected resource.

%% file: tex/s3_empirical_study.tex
\section{x402 Agent Payment Defects}

\begin{figure}[htbp]
    \centering
\includegraphics[width=0.85\columnwidth]{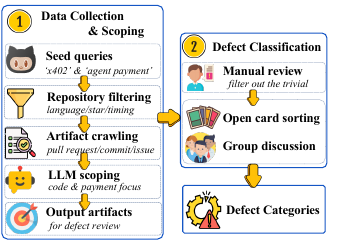}
    \caption{Overview of repository collection and defect classification.}
    \label{fig:defect-classification-pipeline}
\end{figure}

Figure~\ref{fig:defect-classification-pipeline} shows how we build the defect taxonomy. We take GitHub repositories and their development artifacts, including issues, pull requests, and commits, as the analysis objects. We then combine repository-level rules, keyword filtering, and LLM-assisted screening to conduct scoping. Finally, three authors manually reviewed the retained artifacts to filter out trivial ones, and then reached a consensus on nine recurring defect categories through open card sorting~\cite{spencer2009card} and group discussion.

\subsection{Data Collection and Preprocessing}
\subsubsection{Repository Collection and Scoping}
To identify real-world x402 repositories, we searched GitHub using two seed queries: \texttt{x402} and \texttt{agent payment}. A repository was included if either its metadata or its README matched one of the two queries. We then merged the results from the two queries and removed duplicates, obtaining 13,285 candidate repositories. We apply three repository-level filters to the initial pool. First, we keep repositories with at least five stars. Second, we exclude repositories whose primary language indicates non-implementation content, such as documentation-only or configuration-only projects. Third, since Coinbase first introduced x402 on May 6, 2025, we keep only repositories with activity after this date. After applying these filters and manually removing clearly irrelevant repositories, we retain 545 repositories. For the 545 retained repositories, we crawl public GitHub development artifacts, including issues, pull requests, and commits. This crawl produces 9,814 issues, 31,422 pull requests, and 137,725 commits, for a total of 178,961 artifacts. Since most artifacts are unrelated to x402 payment behavior, we apply a high-recall keyword filter using payment-related and defect-related terms~\cite{ray2014large}, such as \texttt{x402}, \texttt{payment}, \texttt{fix}, \texttt{bug}, and \texttt{error}. This step yields 23,116 candidate artifacts for semantic scoping.

\subsubsection{LLM Scoping}
For each keyword-filtered artifact, we provide DeepSeek-V4-Pro~\cite{xu2026deepseek} with a primer on x402 agent-payment background, and we use the model to answer two scoping questions: whether the artifact describes an implementation-level code change, and whether that change is related to payment functionality. We deliberately avoid querying the model for x402-specific recognition because its knowledge cutoff is undisclosed and x402 was only introduced in 2025.
This step removes artifacts that match related keywords but do not describe relevant implementation behavior, such as release announcements, dependency updates, ecosystem listings, and general product discussions. We then manually validate the scoped artifacts and remove remaining false positives, such as generic wallet updates, unrelated payment-provider integrations, documentation-only mentions of x402, and artifacts that discuss payments without exposing an implementation concern. We retain an artifact if it describes a concrete code change, bug report, design flaw, or developer discussion about x402 agent payment behavior. The final retained set for defect classification contains 90 unique artifacts from 37 repositories, including 43 commits, 38 pull requests, and 9 issues.

\subsection{Defect Classification}
We then classify defect categories through open card sorting. The annotation team consists of three authors with backgrounds in software engineering and blockchain/payment systems. Before annotation, the annotators jointly review a small pilot set to align on the scope of x402 payment-flow defects, but no predefined defect taxonomy is given. Each annotator then independently inspects the retained artifacts and creates a card for each observed defect. To make the process auditable, each card records the artifact ID, repository, artifact type, relevant issue/PR/commit excerpt, observed behavior, violated payment-flow obligation, affected x402 component, likely consequence, and a preliminary defect label. We maintain these cards in a shared annotation sheet so that every final category can be traced back to its supporting artifacts.

After independent annotation, the three annotators compare their cards and group recurring implementation mechanisms. Disagreements are resolved in two steps. First, the annotators discuss cases with inconsistent labels or boundaries and update the codebook when a recurring mechanism is identified. Second, all updated category definitions are applied back to previously labeled artifacts to ensure consistency. If an artifact exhibits multiple symptoms, we assign its primary type according to the central violated x402 payment-flow obligation, while recording secondary symptoms in the audit trail. Before adjudication, the annotators achieve a Fleiss' kappa~\cite{fleiss1971measuring} of $\kappa=\texttt{0.87}$ at the broad-family level and $\kappa=\texttt{0.84}$ at the fine-grained-type level, indicating substantial agreement~\cite{landis1977measurement}. After resolving disagreements, this process produces nine code-level x402 agent payment defect categories.

\subsection{Defect Categories}
\label{sec:defect-taxonomy}
From the 90 retained artifacts, we derive nine recurring x402 defect categories. \textcolor{black}{Categories D1--D9 contain 23, 23, 11, 9, 8, 6, 4, 4, and 2 artifacts, respectively. The code examples (e.g., Listing~\ref{lst:settlement-consistency}) are simplified versions of code from real repositories, with project-specific business logic and redundant details omitted while preserving the underlying x402 defects.}

\smallskip

\begin{lstlisting}[style=paysem,
caption={Missing settlement-success gate.},
label={lst:settlement-consistency}]
settlement = facilitator.settle(payment)
headers["PAYMENT-RESPONSE"] = encode(settlement)

# Missing: check settlement.success before delivery.

return protected_resource()
\end{lstlisting}

\defecttag{Settlement inconsistency} This category covers implementations that release paid effects before settlement is confirmed. In x402, a client payment payload, a successful verification result, or a submitted settlement request does not by itself prove that payment has completed. The server must explicitly check that settlement succeeds before returning protected data or recording paid state. \textit{Settlement inconsistency} occurs when code treats authorization, request submission, facilitator transport success, or a returned settlement object as sufficient for delivery. As a result, paid services may be delivered even when settlement fails, remains incomplete, or is retried inconsistently.

\noindent{\bf Example} As shown in Listing~\ref{lst:settlement-consistency}, the server first calls \texttt{facilitator.settle(payment)} and receives a settlement object. It then encodes this object into the \texttt{PAYMENT-RESPONSE} header, which only reports the settlement outcome to the client. The code never uses this outcome to guard the protected operation. Since there is no check that \texttt{settlement.success} is true, execution can still reach \texttt{return protected\_resource()} when settlement fails or the success field is missing. The protected resource is therefore released without a confirmed settlement.

\defecttag{Asset, unit, and network mismatch} This describes implementations that construct or accept a payment under the wrong asset, unit, or network. In x402, a payment obligation is defined not only by the numeric amount, but also by the token identity, token unit, and target blockchain network. A payment can therefore look correct at the numeric level while failing to satisfy the server's intended requirement. \textit{Asset, unit, and network mismatch} occurs when the code uses an inconsistent asset, applies the wrong unit conversion, or creates the payment on a network different from the one declared by the server.

\begin{lstlisting}[style=paysem,
caption={Examples of unit and network mismatches.},
label={lst:asset-network-mismatch}]
# Unit mismatch: amount uses the wrong token unit.
amount = int(price_usdc * 10**18)
req = PaymentRequirements(
    amount=amount,
    asset=USDC_BASE,
    network="base"
)

# Network mismatch: payment ignores req.network.
# DEFAULT_CHAIN is Ethereum
wallet.switch_chain(DEFAULT_CHAIN)
payment = wallet.create_payment(req)
\end{lstlisting}

\noindent{\bf Example} shows two representative mismatches. In the first case, the requirement is for \texttt{USDC\_BASE}~\cite{wahrstatter2020stablecoin}, whose amount should be encoded using the token's 6-decimal unit. However, the code multiplies \texttt{price\_usdc} by \texttt{10**18}, which is a wrong unit scale. As a result, the numeric amount over-scales the intended payment amount by \texttt{10**12} times. In the second case, the payment requirement declares \texttt{network="base"}~\cite{coinbaseBase}, but the wallet is switched to \texttt{"Ethereum"}~\cite{buterin2013ethereum} before the payment is created. The generated payment is therefore constructed under a network different from the one required by the server. In both cases, the code produces a payment object, but the payment does not satisfy the intended asset, unit, or network obligation.

\defecttag{Spender and fee-payer role confusion}
This defect describes implementations that confuse the roles used in blockchain payment execution. At the x402 interface, developers often see a simple payment relationship: a payer pays a recipient for a protected resource. During blockchain settlement, however, two additional roles may matter. The spender is the address that is allowed to move tokens from the payer. The fee-payer is the address that pays network fees for submitting the transaction. Neither role is necessarily the same as the payer or the recipient.

\noindent{\bf Example.} Spender confusion occurs when code gives token-spending authority to the wrong address. As example shown in Listing~\ref{lst:role-confusion}, the code approves the recipient (\texttt{req.payTo}) as the spender, even though settlement is executed by a facilitator or settlement contract. In that case, the settlement executor has no allowance, so settlement may fail. The opposite problem is also possible: the code may grant token-spending authority to an address that should only receive funds.

Fee-payer confusion occurs when code treats the transaction fee payer as the economic payer. In sponsored or relayed payments, one party may pay network fees while another party is the actual payer of the x402 payment. If the implementation checks the fee payer's balance, identity, or authorization as if it were the payment payer, it may reject valid sponsored payments or attribute the payment to the wrong party.

\begin{lstlisting}[style=paysem,
caption={Approving the recipient as the token spender.},
label={lst:role-confusion}]
# req.payTo is the recipient, not necessarily the spender.
token.approve(req.payTo, amount)
\end{lstlisting}

\begin{table}[htp]
\centering
\caption{Representative x402 header migration from V1 to V2. S and C denote server and client, respectively.}
\label{tab:x402-header-versions}
\begingroup
\scriptsize
\setlength{\tabcolsep}{4pt}
\renewcommand{\arraystretch}{1.08}
\resizebox{\columnwidth}{!}{\begin{tabular}{@{}llll@{}}
\toprule
Message & Direction & V1 / legacy & V2 / current \\
\midrule
Payment challenge & S$\rightarrow$C & 402 response body & \texttt{PAYMENT-REQUIRED} \\
Payment payload & C$\rightarrow$S & \texttt{X-PAYMENT} & \texttt{PAYMENT-SIGNATURE} \\
Payment response & S$\rightarrow$C & \texttt{X-PAYMENT-RESPONSE} & \texttt{PAYMENT-RESPONSE} \\
\bottomrule
\end{tabular}
}
\endgroup
\end{table}

\defecttag{Payment header mismatches} This defect describes implementations that mix incompatible x402 message transports across components or protocol versions. In an x402 flow, payment-related messages cross HTTP boundaries at multiple stages. The server returns payment requirements to the client, the client retries the request with a payment payload, and the server may return a payment response after verification or settlement. Table~\ref{tab:x402-header-versions} summarizes the representative transport changes from V1 to V2. V1 carries payment requirements in the HTTP 402 response body and uses legacy \texttt{X-*} headers for payment payloads and responses. V2 moves these messages to the current payment headers.
The defect occurs when one component writes a payment message using one transport convention, while another component reads a different one. The payment data itself may be valid, but the next participant cannot observe it because it is placed in a header or response location that the participant does not inspect. As a result, the protocol handshake breaks at the HTTP transport boundary.

\begin{lstlisting}[style=paysem,
caption={Settlement response written to an unexpected header.},
label={lst:payment-header-mismatch}]
settlement = facilitator.settle(payment)

# Defect: peer expects PAYMENT-RESPONSE.

headers["x-payment-response"] = encode(settlement)
return response(headers)
\end{lstlisting}

\noindent{\bf Example.} As shown in Listing~\ref{lst:payment-header-mismatch}, the server obtains a settlement response and serializes it into a header, but the chosen header name is not the one expected by other x402 components. A client, SDK, proxy, or agent wrapper that reads \texttt{PAYMENT-RESPONSE} will not see the settlement result written under \texttt{x-payment-response}. The payment may have been verified or settled, yet the protocol handshake breaks because the settlement message is exposed through the wrong transport contract.

\defecttag{Paid-resource scoping errors}
This defect describes implementations that assign the wrong payment scope to an incoming request. In an x402 service, the server must first decide whether the requested route, method, tool, or resource requires payment and which payment policy applies to it. This decision can fail in multiple ways, e.g., a paid resource may be treated as free, allowing unpaid access, and a free resource may be treated as paid, incorrectly blocking or charging users. The defect occurs when this paid-resource mapping is incomplete, inconsistent, or fail-open, causing the request to bypass the intended x402 enforcement or receive the wrong payment requirement.

\begin{lstlisting}[style=paysem,
caption={Parsing failure falls through to an unprotected handler.},
label={lst:paid-resource-scoping}]
try:
    paid_route = resolve_paid_route(request)
except ParseError:
    # Defect: parsing failure bypasses payment check.
    return next_handler(request)
    
if paid_route is None:
    return next_handler(request)
return require_x402_payment(paid_route)
\end{lstlisting}

\noindent{\bf Example} Listing~\ref{lst:paid-resource-scoping} shows a fail-open case. The server calls \texttt{resolve\_paid\_route(request)} to determine whether the request matches a paid route. If this step succeeds and returns a paid route, the request is passed to \texttt{require\_x402\_payment}. However, when route parsing raises \texttt{ParseError}, the exception handler directly invokes \texttt{next\_handler(request)}. This fallback treats an unresolved request as if it were a free route. If the unresolved request actually targets a protected resource, the payment check is skipped, and the application handler receives the request without x402 enforcement.

\defecttag{Amount binding failures}
This family describes implementations that verify a payment without binding it to the required amount. In x402, the server-side price, the \texttt{PaymentRequirements} amount, the signed authorization value, and the settlement amount must describe the same payment obligation. For example, \texttt{PaymentRequirements} include a \texttt{scheme}~\cite{x402schemes} field that defines how the amount should be interpreted. Under \texttt{exact} scheme, the signed value must match the advertised amount. Under \texttt{upto} scheme, the client authorizes a maximum amount, and the server should settle only an amount within the authorized bound and the route's usage policy. The defect occurs when code checks that a payment is well formed or signed, but does not ensure that the authorized value matches the amount required for the protected resource. As a result, an underpaid or differently priced payment can satisfy the access check.

\begin{lstlisting}[style=paysem,
caption={Payment verification without amount binding.},
label={lst:amount-binding}]
required = requirements.amount
payload = decode_payment(header)
verify_signature(payload)

# Missing: payload.authorization.value == required.

grant_access()
\end{lstlisting}

\noindent{\bf Example} As demonstrates in Listing~\ref{lst:amount-binding}, the variable \texttt{required} records the amount demanded by the resource, and \texttt{payload} contains the client-provided payment. The call to \texttt{verify\_signature(payload)} only checks authenticity; it does not compare the signed value with \texttt{required}. Because the missing predicate \texttt{payload.authorization.value == required} is never enforced, execution can reach \texttt{grant\_access()} for a payment with the wrong amount.

\defecttag{Payment authorization validity failures}
This defect describes implementations that accept a payment authorization without checking whether it is currently valid and unused. In x402, Signature verification only proves that the authorization was signed by the expected party, yet a signed authorization may still be invalid if it is expired, not yet active, or already consumed. The defect occurs when code treats a valid signature as sufficient for delivery and omits the required validity-window or replay-protection checks. As a result, an expired, premature, or replayed authorization can unlock a paid resource.

\begin{lstlisting}[style=paysem,
caption={Signature verification without authorization validity checks.},
label={lst:authorization-validity}]
auth = decode_payment(header).authorization
verify_signature(auth)
# Missing: check auth.validAfter and auth.validBefore.
# Missing: consume auth.nonce before delivery.

return protected_resource()
\end{lstlisting}

\noindent{\bf Example} Listing~\ref{lst:authorization-validity} shows one of the patterns. The server extracts \texttt{auth} and calls \texttt{verify\_signature(auth)}, which only establishes that the authorization was signed by the expected party. The code does not check \texttt{auth.validAfter} or \texttt{auth.validBefore}, and it does not consume \texttt{auth.nonce} before delivery. As a result, execution can reach \texttt{return protected\_resource()} even for an expired, premature, or replayed authorization.

\defecttag{Recipient binding omissions} This defect describes implementations that verify a payment without checking that the payment is addressed to the recipient required by the server. In x402, the server declares the expected recipient in the payment requirement through \texttt{payTo}. The client then submits a payment payload that contains a signed authorization. This authorization also names a recipient, such as the address in \texttt{authorization.to}. Signature verification can show that the client authorized a transfer, but it does not show that the transfer is payable to the server-declared \texttt{payTo}.
The defect occurs when code accepts a signed payment proof without comparing these two recipients. In that case, a payment can be well formed, correctly signed, and even have the right amount, but still send funds to a different address. The access check can then succeed even though the protected service has not been paid to the required recipient.

\begin{lstlisting}[style=paysem,
caption={Payment verification without recipient binding.},
label={lst:recipient-binding}]
req = PaymentRequirements(payTo=merchant)
payload = decode_payment(header)
verify_signature(payload)
# Missing: payload.authorization.to == req.payTo.

grant_access()
\end{lstlisting}

\noindent{\bf Example} Listing~\ref{lst:recipient-binding} shows this pattern. The server constructs \texttt{req} with \texttt{payTo=merchant} and then decodes the client's \texttt{payload}. The call to \texttt{verify\_signature(payload)} checks authenticity, but it does not prove that the payment is addressed to \texttt{merchant}. Since the missing predicate \texttt{payload.authorization.to == req.payTo} is never enforced, \texttt{grant\_access()} can be reached with a payment authorization for another recipient.

\defecttag{Client retry-state failures}
This defect describes client implementations whose payment retry state is not scoped to the request that triggered the payment. In x402, a client typically sends a request, receives a 402 challenge, creates a payment for that challenge, and retries the same request with the payment attached. The retry state should therefore belong to one logical request and one payment requirement. The defect occurs when the client stores retry state globally, reuses it across unrelated requests, or fails to clear it after the retry finishes. As a result, one request may suppress another request's payment handling, or the same request may enter a retry loop that repeatedly creates or resends payments.

\begin{lstlisting}[style=paysem,
caption={Retry state shared across unrelated requests.},
label={lst:client-retry-state}]
# Shared flag is not scoped to the current request.
if client.payment_retrying:
    return response
    
client.payment_retrying = True
payment = create_payment(challenge)
return send(request, payment)
\end{lstlisting}

\noindent{\bf Example.} Listing~\ref{lst:client-retry-state} shows a shared retry-state error. The client uses one global flag, \texttt{client.payment\_retrying}, to decide whether payment handling is already in progress. Once one request sets this flag, another request that receives its own 402 challenge can take the early \texttt{return response} path without creating a payment. The client therefore treats unrelated requests as if they belonged to the same payment retry. A safer implementation would track retry state by request identifier, challenge, or payment requirement, and clear that state after the retry completes.

%% file: tex/s4_method.tex
\section{Methodology}
\label{sec:methodology}

In this section, we present \paysem{}, a payment-flow-guided detector for x402 agent payment defects. 
\paysem{} first recovers x402-related code facts from a repository, lifts them into payment-flow semantics, seeds defect candidates from taxonomy-derived rules, and reports findings only after bounded semantic review and deterministic confirmation.

\subsection{Overview}

\begin{figure*}[t]
    \centering
    \includegraphics[width=\textwidth]{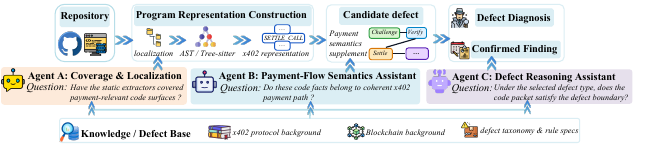}
    \caption{Overview of \paysem{}.}
    \label{fig:methodology}
\end{figure*}

Figure~\ref{fig:methodology} summarizes the workflow of \paysem{}. 
Given an input repository, \paysem{} first constructs a source-grounded representation of x402-related code. 
It locates x402-relevant files, extracts code facts, and connects them into an x402-oriented program graph. At this stage, \agenttag{A} assists coverage and localization by checking whether x402 surfaces are missing from the recovered representation and, when needed, requesting additional deterministic extraction.

\paysem{} then lifts low-level code facts into payment-flow semantics, trying to recover the payment path around the code, i.e., which side of the x402 flow the code belongs to, which payment stages are visible, which payment fields are propagated, and how verification, settlement, handler execution, and delivery are ordered. 
For each potential defect, \paysem{} builds a compact code packet and a candidate payment-flow slice. 
\agenttag{B} reviews this slice to summarize whether the recovered facts form a coherent x402 payment path and to clarify payment roles and field bindings.

After payment-flow semantics are recovered, \paysem{} applies rule specifications derived from Section~\ref{sec:defect-taxonomy}. 
These rules seed candidate defects over the recovered payment-flow slice. 
\agenttag{C} then critiques each candidate against the selected defect boundary using only the semantic boundary and rule context. After that, a final decision is then made by deterministic confirmation checks. 

The knowledge and defect base supports the three LLM agents by providing x402 protocol background, blockchain-payment concepts, defect-boundary rules, examples, and counterexamples. 

\subsection{Knowledge Base and Rule Specifications}
\label{sec:knowledge-base}
Because x402 was introduced only in May 2025~\cite{x402launch} and is still evolving, \paysem{} does not rely on an LLM's parametric memory to interpret protocol details. Instead, we use LLMs mainly for semantic review over code packets, and provide them with a fixed knowledge base prepared before repository analysis. This base makes the relevant protocol and payment assumptions explicit. The knowledge base consolidates the domain assumptions needed to interpret x402 code. It covers the x402 payment lifecycle, the blockchain concepts that affect payment execution, and the defect-boundary knowledge derived from Section~\ref{sec:defect-taxonomy}. 

\subsection{x402 Payment-Flow Representation}
\label{sec:payment-flow-representation}

\ding{182} \paysem{} starts by locating implementation files that may contain x402 or adjacent agent-payment logic. These include application handlers, server or facilitator components, client code, agent integrations, etc. It filters generated files, build artifacts, vendored dependencies, and unrelated tests.
\ding{183} For retained files, \paysem{} parses source code into ASTs~\cite{alfred2007compilers} and extracts structured facts. The first layer captures general code structure, such as functions, route handlers, call sites, response sinks, etc. The second layer captures x402-related behavior, such as payment-header access, HTTP 402 challenges, payment requirement construction, payment payload decoding, verification and settlement calls. These facts are still low-level, e.g., a call named \texttt{verifyPayment} or a call to \texttt{settle} is only a source-level signal. It becomes meaningful only after \paysem{} connects it to the surrounding payment flow.
\ding{184} 
\paysem{} then stores the extracted facts in a repository-level typed graph \(G_R=(V_R,E_R)\). \(V_R\) is the set of nodes, where code source entities (i.e., functions, route handlers, or call sites) and payment events (i.e., reading a payment payload, building payment requirements, or verifying a payment) are represented. \(E_R\) is the set of directed edges, recording how \(V_R\) are connected. Structural edges capture trivial relationships such as containment, function calls, and local value flow. Payment-flow edges capture payment-specific relationships, such as event order, requirement-payload binding, field propagation, role alignment, failure gating, and delivery dependency.
For example, \paysem{} may recover that a route reads a payment header, passes the decoded payload to a verifier, executes a protected handler, and returns a response, yielding a path:
\begin{center}
\resizebox{0.94\columnwidth}{!}{\begin{tikzpicture}[
    flowevent/.style={
        draw=black!35,
        fill=black!4,
        rounded corners=1.2pt,
        inner xsep=4pt,
        inner ysep=2pt,
        font=\footnotesize\scshape
    },
    flowarrow/.style={-{Latex[length=1.6mm]}, line width=0.3pt, draw=black!55}
]
\node[flowevent] (payload) {Payload Read};
\node[flowevent, right=0.55cm of payload] (verify) {Verification};
\node[flowevent, right=0.55cm of verify] (handler) {Handler Execution};
\node[flowevent, right=0.55cm of handler] (delivery) {Delivery};
\draw[flowarrow] (payload) -- (verify);
\draw[flowarrow] (verify) -- (handler);
\draw[flowarrow] (handler) -- (delivery);
\end{tikzpicture}}
\end{center}
The graph is not intended to be a complete whole-program model. It is a task-specific representation that exposes the source-level events, ordering, and field bindings needed for x402 defect detection. In the next stage, \paysem{} extracts from \(G_R\) a smaller candidate-centered slice for each potential defect.

\subsection{Candidate Generation and Payment-Flow Slices}
\label{sec:candidate-generation}

\paysem{} turns each defect category into a rule specification
\(R=\langle \mathit{trigger}, \mathit{condition}\rangle\). The
\emph{trigger} describes when a payment-flow pattern is relevant, and
the \emph{condition} describes the connection that should be visible in a
correct implementation. When a trigger matches in the repository graph
\(G_R\), \paysem{} creates a candidate \(c\) and extracts a
candidate-centered payment-flow slice
\(\mathcal{S}_c=(\mathsf{Ev}_c,\mathsf{Rel}_c,\mathsf{Bind}_c)\).
Here, \(\mathsf{Ev}_c\) contains payment events relevant to \(c\),
\(\mathsf{Rel}_c\) captures how these events are connected in code, and
\(\mathsf{Bind}_c\) records payment fields carried across stages. We use a small notation to express the rules. \(A\leadsto B\) means that
event \(B\) is reachable after event \(A\) on the recovered slice.
\(A\prec B\) means that \(A\) must occur before \(B\). \(x\equiv_c y\)
means that two fields are recovered as the same payment value in
\(\mathcal{S}_c\). A rule reports a candidate when its trigger is present
but its condition is missing, contradicted, or not supported by visible
source facts.

\begin{table}[t]
\centering
\scriptsize
\caption{Rule sketches used by \paysem{} over candidate slices.}
\label{tab:paysem-rules}
\renewcommand{\arraystretch}{1.18}
\begin{tabular}{@{}>{\centering\arraybackslash}p{0.10\columnwidth}
                >{\raggedright\arraybackslash}p{0.34\columnwidth}
                >{\raggedright\arraybackslash}p{0.48\columnwidth}@{}}
\toprule
Category & Trigger & Condition checked by \paysem{} \\
\midrule
\textbf{D1} &
\(\mathrm{Verify}(v)\leadsto \mathrm{Deliver}(d)\) &
\(\exists s.\ \mathrm{SettleSuccess}(s)\leadsto d\) and delivery is guarded by \(s.\mathrm{success}\). \\
\hdashline

\textbf{D2} &
\(\mathrm{Req}(q)\leadsto \mathrm{Tx}(t)\) &
\(\mathrm{asset}_q\equiv_c\mathrm{asset}_t\), 
\(\mathrm{network}_q\equiv_c\mathrm{network}_t\), and compatible amount units are recovered. \\
\hdashline

\textbf{D3} &
\(\mathrm{Approve}(a)\) or \(\mathrm{FeePayer}(f)\) appears in a settlement path &
The approval spender, settlement spender, fee payer, and signer roles are bound to the intended transaction roles. \\
\hdashline

\textbf{D4} &
\(\mathrm{Challenge}\leadsto\mathrm{Proof}\leadsto\mathrm{Response}\) &
The challenge, proof, and response use version-compatible x402 headers and are visible to the receiver. \\
\hdashline

\textbf{D5} &
\(\mathrm{PaidResource}(r)\leadsto\mathrm{Deliver}(r)\) &
The paid resource is resolved before delivery, and delivery is reached only through the intended payment gate. \\
\hdashline

\textbf{D6} &
\(\mathrm{ReqAmount}(a_r)\) and \(\mathrm{AuthAmount}(a_a)\) or \(\mathrm{SettleAmount}(a_s)\) appear &
\(a_r\equiv_c a_a\) or \(a_r\equiv_c a_s\), with the relation required by the payment scheme. \\
\hdashline

\textbf{D7} &
\(\mathrm{Authorization}(p)\leadsto\mathrm{Deliver}(d)\) &
The authorization is within its valid time window and its identifier is consumed before delivery. \\
\hdashline
\textbf{D8} &
\(\mathrm{ReqPayTo}(r)\) and \(\mathrm{AuthTo}(t)\) appear in the same payment path &
\(r\equiv_c t\) before the payment is accepted or the resource is delivered. \\
\hdashline

\textbf{D9} &
\(\mathrm{Challenge}(ch)\leadsto\mathrm{Retry}(req)\) &
Retry state is scoped to the triggering request and challenge, and does not suppress or loop unrelated requests. \\
\bottomrule
\end{tabular}
\end{table}

For each candidate, \paysem{} builds a compact code packet. The packet
contains the matched rule, relevant source slices, graph nodes and edges,
recovered field bindings, nearby guards, and possible rejectors. This
packet is the unit passed to semantic review.

\subsection{Bounded Semantic Review}
\label{sec:semantic-review}

\paysem{} uses three LLM agents for semantic review.

\agentheading{A}{Coverage and localization}
\agenttag{A} checks whether a candidate has enough source context. Its input is the current graph and the files, functions, and code slices linked to x402 payment behavior, such as routes, verification helpers, settlement calls, and wallet code. It looks for missing context that may explain the candidate, such as an outer middleware or helper that already performs the required check. Its output is a short coverage record and, when needed, requests for deterministic extraction of additional files or functions.

\agentheading{B}{Payment-flow semantics}
\agenttag{B} reads the candidate code packet and summarizes the recovered payment flow. It identifies what part of the x402 flow the candidate belongs to, such as requirement construction, payload verification, settlement, or delivery. It also records the key fields connected across the flow, such as amount, recipient, asset, network, nonce, and settlement result. Its output is a semantic record \(M_c\), which describes the payment path for the next stage. \agenttag{B} does not decide whether the candidate is a defect, and its output is a semantic record \(M_c\). 

\agentheading{C}{Defect-boundary critique}
\agenttag{C} checks whether the candidate really matches the selected defect rule. It reads the code packet, the recovered payment path, the semantic record from \agenttag{B}, and the rule definition. It then explains whether the candidate fits the rule, whether visible code contradicts it, or whether another defect category is a better explanation. Its output is a boundary record \(D_c\). 

\noindent\textbf{Bounded use of LLMs.}
The LLM agents are bounded in two ways. First, they return structured records rather than free-form bug reports. Second, they cannot create source facts that are not present in the recovered packet. If an agent points to missing context, \paysem{} treats this as a request for deterministic extraction or as a reason to withhold confirmation.

\subsection{Deterministic Confirmation and Reporting}
\label{sec:confirmation-reporting}

The final stage is the only stage that emits reports. Given a candidate \(c\), its slice \(\mathcal{S}_c\), the semantic record \(M_c\) from \agenttag{B}, and the boundary record \(D_c\) from \agenttag{C}, \paysem{} confirms a finding only when the source facts support the selected rule, the recovered payment path violates the rule condition, and no visible code explains away the candidate. Such rejectors include outer middleware, helper functions, wrappers, or libraries that already enforce the missing check. \paysem{} reports the defect type, choosing the boundary that best explains the recovered payment-flow failure. For each confirmed finding, \paysem{} emits the defect type, source locations, relevant payment-flow landmarks, the violated condition, and a developer-facing explanation.

%% file: tex/s5_eval.tex
\section{Evaluation}
\label{sec:evaluation}
In this section, we organize the evaluation of \paysem{} through the following research questions.
\subsection{Experimental Setup}
\noindent\textbf{Environment.}
Experiments are conducted on a MacBook equipped with an Apple M4 processor and 16 GB RAM. LLM-assisted stages in \paysem{} use DeepSeek-V4-Flash~\cite{xu2026deepseek} with temperature~0, provider-default sampling.

\noindent\textcolor{black}{\textbf{Runtime, cost, and stability.} \paysem{} analyzes each repository in 1--6 minutes, with LLM API costs of \$0.0017--\$0.0050 at DeepSeek's June 2026 prices~\cite{deepseekPricing}. To limit run-to-run variation, \paysem{} uses deterministic pre-LLM stages, temperature~0, and structured outputs. Under this configuration, we run each of the 90 known-defect cases three times, and all three runs produce the same result for every case.}

\noindent\textbf{Datasets.}
The evaluation uses three datasets. The first is the 90 validated defects from Section~\ref{sec:defect-taxonomy}, each paired with its repository snapshot, defect category, and source region, and used to measure detection at the category and source-region levels. The second is an extended set of 300 repositories sampled from our x402-related pool after excluding the 37 repositories from Section~\ref{sec:defect-taxonomy}. The third is the subset of manually confirmed findings submitted to developers.

\noindent We summarize the following research questions to evaluate \paysem{}.
\begin{description}
    \item[\textbf{RQ1.}] \textcolor{black}{Can \paysem{} recover known x402 payment defects?}
    \item[\textbf{RQ2.}] Can \paysem{} find defects at scale? 
    \item[\textbf{RQ3.}] \textcolor{black}{Do developers acknowledge \paysem{} reports?}
\end{description}

\subsection{\textcolor{black}{Answer to RQ1: Known-Defect Recovery}}
\textcolor{black}{To answer RQ1, we run \paysem{} on the 90 validated cases from Section~\ref{sec:defect-taxonomy} and interpret the results as known-defect recovery because these cases informed both the taxonomy and \paysem{}'s design. We further compare \paysem{} with simpler alternatives and ablate each agent to assess its contribution.} We manually check each report to determine whether it identifies the expected defect category and whether the reported source location matches the implementation mechanism.
As shown in Table~\ref{tab:rq-family-results}, \paysem{} reports 85 candidates for the 90 cases. Manual review confirms 82 true positives (\(TP\)) and 3 false positives (\(FP\)), yielding 96.5\% precision \((\frac{TP}{TP+FP})\), 91.1\% recall \((\frac{TP}{N})\), and a 93.7\% F1 score \((\frac{2\cdot \mathrm{Precision}\cdot \mathrm{Recall}}{\mathrm{Precision}+\mathrm{Recall}})\), where \(N=90\). The true positives cover all nine defect families, showing that \paysem{} can recover a broad range of known x402 defects.
The 3 false positives are concentrated in \textit{D1} and \textit{D2}. Manual inspection shows that these false positives mainly come from incomplete local context. The reported code has the same surface pattern as a defect, but the surrounding execution path shows that it is used only in a non-production path, a fallback path, or a path already guarded by configuration. The 5 no-report misses require information that is difficult to recover from local payment-flow slices. For example, in \textit{D1} miss case, the problem is not that settlement is absent, but that the facilitator waits for a blockchain receipt using a timeout that is too short for a specific network. The code contains a settlement path, so \paysem{} does not treat it as a missing-settlement defect, but the too-short waiting policy can let the response path continue before the payment is actually confirmed.

\noindent\textcolor{black}{\textbf{Baseline comparison.} To the best of our knowledge, no established x402-specific code-analysis tool or comparable research baseline is available. We therefore compare \paysem{} with static and LLM-only alternatives. (1) \textit{Static baselines.} Keyword search using x402-related API names, payment fields, and headers (e.g., \texttt{verify}, \texttt{payTo}, and \texttt{X-PAYMENT}) returns matches in both safe and unsafe code. Handcrafted static rules and Semgrep-style patterns~\cite{bennett2024semgrep,semgrepDocs} match local verification and settlement calls, payment-requirement fields, payment-header accesses, and response writes. However, they cannot determine whether settlement success guards resource delivery across helper, wrapper, or middleware boundaries, or whether payment fields remain consistently bound across the payment flow. These baselines therefore serve only as coarse localization signals and do not produce reliable defect-level decisions. (2) \textit{LLM-only baseline.} We randomly sample 20 known-defect cases covering all nine categories. Based on the CyberGym leaderboard as of the submission date~\cite{wang2026cybergym}, we evaluate the five highest-ranked models available to us, i.e., GPT-5.5~\cite{openaiGPT55}, GPT-5.4~\cite{openaiGPT54}, Claude Opus 4.6~\cite{claudeOpus46}, Claude Sonnet 4.6~\cite{claudeSonnet46}, and Claude Opus 4.5~\cite{claudeOpus45}. All five models receive the same repository code excerpts and prompt asking them to identify any payment-flow defect, its category, source region, and payment-flow explanation. GPT-5.5 and Claude Opus 4.6 are difficult to use consistently because safety guardrails block defect analysis, while the other three produce poorly grounded outputs. Claude Sonnet 4.6 performs best but only vaguely identifies 6 of the 20 defects, without precise source locations or clear payment-flow explanations.}

\noindent\textcolor{black}{\textbf{Ablation study.} We run \paysem{} on the same 90 known-defect cases with one agent omitted at a time. Each run starts from the candidates, source slices, and program facts generated by static analysis. The remaining agents use DeepSeek-V4-Flash at temperature~0 with structured outputs.
Without Agent~A, Agents~B and~C work from the initial static evidence and receive no coverage assessment or requests for additional context from A.
Without Agent~B, Agent~C reviews the static evidence and Agent~A's coverage assessment without a separate reconstruction of the payment path.
Without Agent~C, the pipeline retains the coverage assessment and payment-path reconstruction and skips the review of the defect definition and counterevidence.
Full \paysem{} correctly recovers 82 of the 90 cases. Omitting Agent~A reduces this count to 4, with the other 86 reports failing to match the expected category or source context. Omitting Agent~B reduces it to 29, with no report for the other 61 cases. Omitting Agent~C reduces it to 55, with the other 35 reports assigning the wrong defect category.
These results underscore the importance of the complementary agent roles in \paysem{}.}

\rqanswer{RQ1}{\textcolor{black}{\paysem{} recovers 82 of 90 known defects, achieving 96.5\% precision, 91.1\% recall, and 93.7\% F1. Baseline results show that simpler alternatives are insufficient, while ablations show that each agent is important for maintaining \paysem{}'s performance.}}

\subsection{Answer to RQ2: Discovery of Unknown Defects}
\label{sec:rq2}
\textcolor{black}{To assess the practical applicability of \paysem{} in detecting new instances of the nine defect categories,} we run \paysem{} on an expanded dataset of the top 300 repositories in our x402-related repository pool. \paysem{} reports 85 new issues, and manual review by the same three-author team from Section~\ref{sec:defect-taxonomy} confirms that 77 describe real x402 defects. \textcolor{black}{During manual validation, each of the three authors first independently reviews every issue reported by \paysem{}. Using the fixed repository snapshot, each author examines the cited source locations and the recovered payment-flow slice to check whether the code exhibits the reported defect mechanism and satisfies the corresponding defect definition. The authors then compare their assessments and discuss any disagreements. We retain an issue as author-validated only when all three authors agree that it meets the defect definition.} We also manually checked repositories where \paysem{} does not confirm findings. Among the remaining 215 repositories, the three authors each sample 30 repositories without overlap. In these sampled repositories, we do not find cases that clearly matched our defect categories, while many repositories already implement the standard x402 payment flow.

\begin{table}[t]
\centering
\scriptsize
\caption{Results for RQ1 and RQ2.}
\label{tab:rq-family-results}
\renewcommand{\arraystretch}{1.06}
\resizebox{\columnwidth}{!}{\begin{tabular}{@{}llrrrrrrrrr@{}}
\toprule
RQ & Metric & D1 & D2 & D3 & D4 & D5 & D6 & D7 & D8 & D9 \\
\midrule
RQ1 & Samples
& 23 & 23 & 11 & 9 & 8 & 6 & 4 & 4 & 2 \\
RQ1 & Share
& 25.6\% & 25.6\% & 12.2\% & 10.0\% & 8.9\% & 6.7\% & 4.4\% & 4.4\% & 2.2\% \\
RQ1 & Report
& 22 & 20 & 10 & 9 & 8 & 6 & 4 & 4 & 2 \\
RQ1 & Miss
& 1 & 3 & 1 & 0 & 0 & 0 & 0 & 0 & 0 \\
RQ1 & TP / FP
& 21 / 1 & 18 / 2 & 10 / 0 & 9 / 0 & 8 / 0 & 6 / 0 & 4 / 0 & 4 / 0 & 2 / 0 \\
\midrule
RQ2 & Count
& 33 & 4 & \(\times\) & 3 & 6 & 11 & 4 & 16 & \(\times\) \\
RQ2 & Share
& 42.9\% & 5.2\% & \(\times\) & 3.9\% & 7.8\% & 14.3\% & 5.2\% & 20.8\% & \(\times\) \\
\bottomrule
\end{tabular}}
\end{table}

As shown in Table~\ref{tab:rq-family-results}, the confirmed findings are not evenly distributed across defect families. The largest group is D1, \textit{settlement inconsistency}, with 33 confirmed cases (42.9\%), suggesting that settlement is the most fragile part of current x402 implementations. After manual inspection, we find that developers used to execute task handlers before a settlement is known to have succeeded, or conduct verify-only flows that release paid resources without a later settlement gate. The next largest groups are D8 \textit{Recipient binding omissions} and D6 \textit{Amount binding failures}, with 16 and 11 confirmed cases, respectively. We also observe and confirm smaller numbers of \textit{Paid-resource scoping errors}, \textit{Asset, unit, and network mismatch}, \textit{Payment authorization validity failures}, and \textit{Payment header mismatches}. In contrast, \paysem{} does not confirm new D3 \textit{Spender and fee-payer role confusion} or D9 \textit{Client retry-state failures} in this run. This does not imply that these families are absent from the ecosystem.

Among the 85 reported issues, eight are rejected by manual review. Most false positives come from incomplete context rather than arbitrary keyword matches. In several cases, \paysem{} flags a local route or middleware because information such as settlement, recipient binding, or amount checking is not visible in the candidate slice, but manual inspection finds an outer wrapper/function that enforces the missing condition elsewhere. Other false positives arise from intentionally non-settling demo code or test-only payment paths that are not complete service logic at the beginning.

\rqanswer{RQ2}{\textcolor{black}{On an expanded dataset of 300 repositories, \paysem{} reports 85 candidates, of which 77 are validated by the authors as x402 defects, demonstrating its practical applicability in the wild.}}

\subsection{\textcolor{black}{Answer to RQ3: Developer Acknowledgments and Fixes}}
\label{sec:rq3}
\textcolor{black}{To answer RQ3, we submit the 77 author-validated findings from RQ2 to developers as GitHub issue reports. Each report includes the affected source locations, the defect mechanism, and fix suggestions. We count a public reply as substantive if it assesses the reported behavior. For example, when a maintainer says they will look into an issue and posts no follow-up, we classify the report as having no substantive public response. By the submission date, 17 of the 77 reports receive a substantive public response. Maintainers acknowledge the reported defect mechanism in 16 cases and explain that the behavior is intentional in one case. The remaining 60 reports receive no substantive public response. Developers implement corresponding fixes in 11 projects.} We therefore demonstrate two case studies below.

\noindent\textbf{Case study 1:} \textit{Amount binding in a token-based verifier} in \texttt{Bitterbot-AI/bitterbot-desktop ($\star$2.4k)}~\cite{bitterbotDesktop}. Bitterbot~\cite{bitterbotDesktop} is a AI agent platform, where agents can package and exchange learned skills. Here, x402 protects the agent skill marketplace by verifying USDC~\cite{mita2019stablecoin} payments, and the x402 payment amount is then used in its accounting business logic. \paysem{} report an \textit{Amount binding failures} issue in the verification path. The verifier first derives the accepted amount from the decoded payment token (\texttt{x402-verify.ts:65--69}). The same value is included in the signed canonical payload, together with the transaction hash, sender, recipient, timestamp, and version (\texttt{x402-verify.ts:91--100}). However, the on-chain receipt validation only checks transaction success and whether it reaches the expected recipient (\texttt{x402-verify.ts:140--168}), but does not compare the decoded accepted payment amount against either the declared amount or the required minimum. The accepted amount then flows into the purchase result as \texttt{amountUsdc} (\texttt{payment.ts:114--120}) and is later used to record the purchase and compute revenue shares (\texttt{a2a-http.ts:292--308}). \textbf{Response.} The maintainer confirms the report, explaining that the signature did prevent third-party tampering but did not prevent a malicious buyer from declaring an amount larger than the actual ERC-20 transfer. Also, the follow-up fix decoded the on-chain value, requiring it to cover the declared amount.

\noindent\textbf{Case study 2:} \textit{settlement gating before completed artifacts}
in \texttt{GetBindu/Bindu ($\star$7k)}~\cite{bindu} Bindu~\cite{bindu} is an identity, communication, and payments layer for AI agents. x402 here is used as a payment gate for agent tasks, i.e., the server in Bindu~\cite{bindu} verifies payments before dispatching the request, while settlement is deferred until the task lifecycle reaches completion.
\paysem{} report \textit{Settlement inconsistency} in this paid task lifecycle. It first verifies the x402 payment and attaches the payment payload, verify response, and other information to the request state, with a comment that settlement would happen at task completion (\texttt{x402\_middleware.py:188--219}). The worker then executes the agent and collects results before settlement is attempted (\texttt{worker.py:153--179}). When the task enters the completed state, the server builds protocol messages and artifacts, attempts payment settlement if payment context was present, and then persists the task(\texttt{server/worker.py:480--505}). However, if settlement fails, the settlement helper does not abort completion or change the terminal task state (\texttt{server/worker.py:586--610}). \textbf{Response.} The maintainer confirms the report and ships a two-step fix. First, the worker is changed to treat settlement as a gate before artifact delivery, and failed, or exceptional settlement now transitions the task to a failed state, preventing artifact delivery. Second, the lifecycle is further changed to a settle-first ordering, so settlement runs before task execution.

\rqanswer{RQ3}{\textcolor{black}{Of the 77 author-validated findings submitted to developers, 17 receive substantive public responses. Maintainers acknowledge the reported defect mechanism in 16 cases and describe intentional behavior in one case. The remaining 60 receive no substantive public response. Developers implement corresponding fixes in 11 projects.}}

%% file: tex/s6_discussion.tex
\section{Discussion}

\subsection{Blockchain Domain Risks in x402}

x402 exposes payment through an HTTP-style interface, but many implementation mistakes in our study come from blockchain-specific payment semantics. Developers cannot treat a payment payload as an opaque proof that simply unlocks a resource. To decide whether a request has been paid correctly, the implementation must also understand which address pays, which address receives funds, which asset and network are used, which amount is authorized or transferred, which spender can move tokens, and when settlement is final enough for delivery. This domain gap appears across several defect families. For example, blockchain knowledge such as EIP-3009~\cite{erc3009} is needed for \textit{D8}, where a valid signature does not by itself prove that the signed recipient matches the server's payment requirement. We also observe a Solana-specific case where the main risk is not a missing \texttt{/verify} or \texttt{/settle} call, but incomplete validation of the transaction instructions that a facilitator signs, verifies, or settles. If these transaction details are not checked, a facilitator may sign or accept a transaction that looks related to the payment request but does not actually transfer the expected token to the expected recipient, or that shifts fees and authority to a different account than the application assumes. This case is solo, so we do not promote them into a separate category. However, they show that x402 implementations can be correct at the HTTP boundary while still being under-checked at the blockchain payment layer.

We believe that x402 and broader agent-payment developers need basic blockchain domain knowledge to help avoid a meaningful portion of these risks.

\subsection{Threats to Validity}
\noindent\textbf{Internal validity.}
Our taxonomy depends on manual interpretation of early x402 development artifacts. Since agent payment is an emerging setting, some artifacts are informal and difficult to understand. To reduce this threat, we asked three authors with backgrounds in software/agent/blockchain systems to independently inspect artifacts. We resolved disagreements through discussion and measured inter-annotator agreement before adjudication using Fleiss' kappa~\cite{fleiss1971measuring}. Although manual judgment cannot be fully eliminated, this process helps keep the taxonomy traceable and auditable. \textcolor{black}{Another threat is that the 77 findings in RQ2 are validated by the same authors who developed the taxonomy and \paysem{}, rather than by independent evaluators. This prior knowledge may influence the interpretation of ambiguous candidates.}

\noindent\textbf{External validity.}
Our dataset may not cover all x402 or agent-payment defects. \textcolor{black}{First, the evaluation on the expanded set of 300 repositories in Section~\ref{sec:rq2} lacks exhaustive ground truth and therefore cannot estimate independent recall. Moreover, \paysem{}'s rule specifications do not establish coverage beyond the nine defect categories in Section~\ref{sec:defect-taxonomy}.} \textcolor{black}{In addition,} private deployments and closed-source projects are outside our corpus. However, existing papers, technical blogs, and protocol documents provide limited source-code evidence about real implementation defects. We therefore collect evidence from public GitHub repositories, issues, pull requests, and commits, where both code and developer discussions are observable. To our knowledge, this is the first dataset of x402 agent payment defects.

%% file: tex/s7_relatedwork.tex
\section{Related Work}
\label{sec:related-work}

\subsection{x402 and Agent-Payment Security}
Recent research has begun to analyze x402 from protocol and security perspectives. Li et al. analyze attacks involving authorization, binding, replay protection, and web-layer handling~\cite{li2026five}, while Ling et al. study logic flaws caused by the mismatch between synchronous HTTP interactions and asynchronous blockchain settlement~\cite{ling2026free}. Studies propose defenses or extensions: Li et al. introduce A402 to bind payment finalization with service execution and result delivery~\cite{li2026a402}, and Stantchev proposes pre-execution middleware for metadata filtering, spending-policy enforcement, and replay prevention~\cite{stantchev2026hardening}. Work on agent-payment ecosystems positions x402 as one design for agent-to-agent payments~\cite{zhang2026sok,vaziry2025towards}.

\subsection{Empirical Studies and Taxonomies of Defects}
As blockchain software expands into specialized application domains, its defects are becoming more context-dependent~\cite{ting2018understanding}. Empirical defect studies address this trend by characterizing failure patterns from real-world evidence and organizing them into actionable taxonomies. In blockchain security, this approach has been used to define application-specific defects that are difficult to capture with generic vulnerability categories. Chen et al. summarize 20 Ethereum contract defects from posts and real contracts~\cite{chen2020defining}, while Yang et al. define five NFT-contract defects and build the NFTGuard detector~\cite{nftguard}. Wang et al. further characterize EVM-Inequivalent Code Smells in multi-chain reuse contracts and derive six smell categories from audit reports and Stack Overflow posts~\cite{wang2025copy}. These studies provide methodological precedent for constructing domain-specific taxonomies, while our work applies this principle to code-level x402 agent-payment implementations.

This paper addresses a gap between these two lines of research. Existing x402 studies mainly examine protocol-level risks and defenses, while empirical defect studies develop taxonomies for other blockchain application domains. In contrast, we study repository-level x402 implementation code, where HTTP handling, off-chain service logic, and blockchain settlement interact. To our knowledge, this is the first repository-grounded taxonomy and detector for code-level defects in x402 agent-payment systems.

%% file: tex/s8_conclusion.tex
\section{Conclusion}
This paper studies code-level defects in x402 agent-payment systems. From 545 repositories and 178,961 development artifacts, we derive nine recurring defect categories and introduce \paysem{}, a payment-flow-guided detector. \textcolor{black}{In the known-defect evaluation, \paysem{} recovers 82 of the 90 cases that inform its design, with 96.5\% precision, 91.1\% recall, and a 93.7\% F1 score. On an extended set of 300 repositories, \paysem{} reports 85 candidates, and the authors confirm 77 as defects through manual review. By the submission date, developers acknowledge 16 of these reports in 17 substantive public replies, and 11 projects implement fixes.}